\documentclass[twocolumn]{aastex702}

\newcommand*{\arcminute}{\si{\arcminute}}
\newcommand*{\arcsecond}{\si{\arcsecond}}

\usepackage{graphicx} 

\begin{document}

\title{Known Ultracool Dwarfs in Vera C. Rubin Observatory Early Data Preview 2}

\begin{NoHyper}    
\correspondingauthor{John E. Gizis}
\end{NoHyper}

    \author[orcid=0000-0002-8916-1972]{John E. Gizis}
    \email{gizis@udel.edu}
    \affiliation{Department of Physics \& Astronomy, University of Delaware, Newark, DE 19716, USA}
 
    \author[orcid=0000-0003-1202-3683,sname='Honaker']{Easton J. Honaker}
    \altaffiliation{Delaware Space Grant Graduate Fellow}
    \affiliation{Department of Physics \& Astronomy, University of Delaware, Newark, DE 19716, USA}
    \email{ehonaker@udel.edu}  

    \author[orcid=0009-0004-9338-541X,sname='Tjia']{Angelina K. Tjia}
    \affiliation{Department of Physics \& Astronomy, University of Delaware, Newark, DE 19716, USA}
    \email{atjia@udel.edu}  

    \author[orcid=0000-0002-1286-061X,sname='Shakespear']{Zacory Shakespear}
    \affiliation{Department of Physics and Astronomy, Brigham Young University, Provo, UT 84602}
    \email{zacoryds@student.byu.edu}  

    \author[0000-0002-3481-9052]{Keivan G.\ Stassun}
    \affiliation{Department of Physics and Astronomy, University of Georgia, Athens, GA 30602, USA}
    \email{keivan.stassun@uga.edu}

\begin{abstract}
We analyze Vera C. Rubin Observatory Early Data Preview 2 photometry of 954 known nearby ultracool dwarfs. We provide median colors and smooth polynomial relationships as a function of spectral type from M7 to T8. These are suitable for photometrically classifying very-low-mass stars and brown dwarfs identified with the Legacy Survey of Space and Time (LSST). We compare LSST and Pan-STARRS1 photometry, and find differences from pre-survey expectations for the $y$ band: T dwarfs are ${\sim}0.2$ mags fainter at $y$ than expected. We also analyze LSST measurements of faint ($18<z<23$) L dwarfs previously discovered with the Dark Energy Survey, dmeonstrating LSST can classify early L dwarfs to distances of ${\sim}400$ pc. 
\end{abstract}


\section{Introduction}

In June 2026, the  NSF-DOE Vera C. Rubin Observatory, funded by the U.S. National Science Foundation and the U.S. Department of Energy's Office of Science, began the 
Legacy Survey of Space and Time (LSST; \citealt{2019ApJ...873..111I}). LSST observes images, photometry and astrometry in six bands: 
$u$ (${\sim}320$ nm -- 400 nm), 
$g$ (${\sim}400$ nm -- 550 nm),
$r$ (${\sim}550$ nm -- 690 nm), 
$i$ (${\sim}690$ nm -- 820 nm), 
$z$(${\sim}820$ nm -- 920 nm), 
$y$ (${\sim}920$ nm -- 1060 nm).
The initial science case laid out in the LSST Science Book \citep{2009arXiv0912.0201L} recognized that this survey holds tremendous potential for the discovery and characterization of very-low-mass stars, brown dwarfs, and planetary-mass objects, collectively called ultracool dwarfs (UCDs) when they have spectral types of M7 or later. \citet{2025AJ....170..360Z} and  \citet{2026ApJ..1004..214H} used LSST Data Preview 1 to demonstrate the discovery of new ultracoool dwarfs. Early Data Preview 2 (EDP2, \citealt{RTN-115}) is the first public dataset that was obtained with the Simonyi Survey Telescope and the LSST Camera \citep{10.71929/rubin/2571927}. EPD2 consists of science verification data obtained in 2025 including deep coadds for ${\sim}3000$ square degrees, four Deep Drilling Fields, and photometry for single visits in single filters for ${\sim}15000$ square degrees.  

The last three decades of multi-wavelength surveys from the optical to mid-infrared have led to the discovery of thousands of ultracool dwarfs including nearly volume-complete full-sky samples out to 20 pc \citep{2024ApJS..271...55K,2024ApJ...967..115B}. LSST will characterize many known ultracool dwarfs in addition to making new discoveries. The most comparable wide-area far-red surveys to LSST are Pan-STARRS1 (PS1; \citealt{2016arXiv161205560C}), the six-year Dark Energy Survey (DES; \citealt{2026ApJS..282...62B}), and the Gaia Mission \citep{2016AnA...595A...1G}. PS1 surveyed the sky north of $-30^\circ$ in $grizy_{\rm {P1}}$.  \citet{2018ApJS..234....1B} reported PS1 photometry, and in many cases proper motions, of 1617 spectroscopically confirmed L and T dwarfs. 
DES surveyed in $izY_{\rm DES}$. \citet{2019MNRAS.489.5301C} and \citet{2023MNRAS.522.1951D} identified nearly 20,000 candidate ultracool dwarfs brighter than $z_{\rm DES} \le 23$ in an area of ${\sim}4800$ square degrees. 
 Searches in PS1, DES, LSST DP2 have also relied on matches to near-infrared and mid-infrared surveys such as the VISTA Hemisphere Survey (VHS; \citealt{2013Msngr.154...35M}), WISE \citep{2010AJ....140.1868W}, CatWISE \citep{2021ApJS..253....8M}, and Euclid \citep{2025AnA...697A...1E} surveys. 
The Gaia Mission, however, allowed ultracool dwarfs to be discovered by their parallaxes \citep{2018AnA...619L...8R,2019MNRAS.485.4423S} over the full sky using the broad $G$ (${\sim}330$nm -- 1050 nm), with useful information from the $G_{RP}$ (${\sim}640$nm -- 1050 nm) band. The Gaia Nearby Star Catalog (GCNS, \citealt{2021AnA...649A...6G}) lists all known stars within 100 pc.    

The discovery and characterization of ultracool dwarfs with Early Data Preview 2 requires an understanding of the Rubin Observatory photometric system as realized on sky. In principle, the LSST AB magnitudes for any known spectral energy distribution (SED) may be predicted with the system response curves released by the Rubin Observatory.\footnote{Note that these curves are designed to represent the full ten-year survey, and include projected degradations.} The same is true for the PS1 \citep{2012ApJ...750...99T} and DES systems \citep{2018AJ....155...41B}. \citet{2025AJ....170..360Z} used synthetic models to predict transformations between the PS1 and LSST systems, and thereby constructed a machine learning training set for LSST from the PS1 ultracool dwarf dataset.  
EDP2 covers enough area that we can make use of the actual Rubin Observatory observations as realized on sky. Throughout, we use $r$, $i$, $z$, and $y$ to mean the LSST EDP2 reported AB magnitudes, and specifically label observations taken in other systems.  We do not report $u$ or $g$ because UCDs are expected to be very faint in those bands.

In this paper, we study the properties of ultracool dwarfs listed in the Ultracool Sheet \citep{best_2020_4169085}. We analyze LSST EDP2 photometry for 954 spectroscopically confirmed ultracool dwarfs. 
We discuss the observed properties of M, L and T dwarfs in Section~\ref{sec:colors}. We compare the LSST on-sky system to PS1 and DES in Section~\ref{sec:transforms}.  

%
%

\section{Data\label{sec:data}}

We make use of the $rizy$ PSF photometry reported in three different EDP2 databases: The Source, Object, and ForcedSource tables. The Source table is based on the individual 30-second visits. If the pipeline detection algorithm detects a star in that visit --- {\it with no input from any other images} --- then the star's position and calibrated flux is measured using PSF-fitting, and this is called a Source. The pipeline produces deep coadds (stacked images) in a given filter by combining all suitable individual exposure; this typically requires at least three visits in that filter. If the pipeline detection algorithm detects a star in the deep coadd, the star's position and calibrated flux is measured using PSF-fitting. This measurement of a star (or galaxy) is called an Object and assigned a unique ObjectId. Objects are associated and measured across all coadds; in the ideal case where there is a deep coadd in all six filters, the Object is measured in all six bands. Finally, the pipeline returns to the individual visit images for all filters and measures the calibrated PSF flux at the position of the Object. This is called the FourcedSource table. 


\begin{deluxetable*}{l}
\tabletypesize{\scriptsize}
\tablecolumns{1}
\tablecaption{Comprehensive Reference List \label{tab:ref}}
\tablehead{\colhead{References}}
\startdata
\multicolumn{1}{m{\textwidth}}{\citet{1979ApJ...233..226L}; \citet{1979lccs.book.....L}; {\citet{1979nlcs.book.....L}}; {\citet{1981MNRAS.196p..15R}}; {\citet{1985MNRAS.213..257G}}; {\citet{1986ApJ...305..784G}}; {\citet{1991AJ....101..662B}}; {\citet{1991AJ....102.1180S}}; {\citet{1991ApJ...367L..59R}}; {\citet{1991ApJS...77..417K}}; {\citet{1991MNRAS.252P..61I}}; {\citet{1993AJ....105.1045T}}; {\citet{1993AJ....105.1169T}}; {\citet{1993ApJ...414..279T}}; {\citet{1995AJ....109..797K}}; {\citet{1995AJ....110.1838R}}; {\citet{1997AnA...327L..25D}}; {\citet{1997AJ....113..806G}}; {\citet{1997AJ....113.1421K}}; {\citet{1997PASP..109..849G}}; {\citet{1998AnA...338.1066T}}; {\citet{1998ApJ...509..836L}}; {\citet{1999AnA...350L..62S}}; {\citet{1999AnA...351L...5E}}; {\citet{1999AnAS..135...41D}}; {\citet{1999AJ....118.2466M}}; {\citet{1999ApJ...519..802K}}; {\citet{2000AJ....119..928F}}; {\citet{2000AJ....120..447K}}; {\citet{2000AJ....120.1085G}}; {\citet{2000AJ....120.1100B}}; {\citet{2000ApJ...536L..35L}}; {\citet{2000ApJ...538..363B}}; {\citet{2001AnA...380..590P}}; {\citet{2001AJ....121.1710R}}; {\citet{2002AnA...389L..20L}}; {\citet{2002AnA...390L..27M}}; {\citet{2002AJ....123..458S}}; {\citet{2002AJ....123.2828C}}; {\citet{2002AJ....123.3409H}}; {\citet{2002AJ....124..519R}}; {\citet{2002AJ....124.1170D}}; {\citet{2002AJ....124.1190L}}; {\citet{2002ApJ...564..421B}}; {\citet{2002ApJ...564..452L}}; {\citet{2002ApJ...564..466G}}; {\citet{2002ApJ...575..484G}}; {\citet{2002MNRAS.329..109S}}; {\citet{2002MNRAS.329..543D}}; {\citet{2002MNRAS.336L..49S}}; {\citet{2003AnA...397..575P}}; {\citet{2003AnA...403..929K}}; {\citet{2003AJ....125.3302G}}; {\citet{2003AJ....126..975T}}; {\citet{2003AJ....126.1526B}}; {\citet{2003AJ....126.2421C}}; {\citet{2003AJ....126.2487B}}; {\citet{2003AJ....126.3007R}}; {\citet{2003ApJ...594..510B}}; {\citet{2003IAUS..211..197W}}; {\citet{2004AnA...416L..17K}}; {\citet{2004AnA...421..643R}}; {\citet{2004AnA...425..519S}}; {\citet{2004AJ....127.2856B}}; {\citet{2004AJ....127.2948V}}; {\citet{2004AJ....127.3553K}}; {\citet{2004AJ....128.2460H}}; {\citet{2004ApJ...604L..61C}}; {\citet{2004ApJ...614..398L}}; {\citet{2005AnA...435..363D}}; {\citet{2005AnA...440.1061L}}; {\citet{2005AnA...440L..55B}}; {\citet{2005AnA...441..653C}}; {\citet{2005AJ....130..337C}}; {\citet{2005PASP..117..676R}}; {\citet{2006AnA...446..515P}}; {\citet{2006AJ....131.2722C}}; {\citet{2006AJ....132..891R}}; {\citet{2006ApJ...637.1067B}}; {\citet{2006ApJ...639.1120K}}; {\citet{2006ApJ...644..364A}}; {\citet{2006ApJ...645.1485B}}; {\citet{2006ApJ...651L..57A}}; {\citet{2006MNRAS.366L..40P}}; {\citet{2006MNRAS.373..781L}}; {\citet{2006PASP..118..659L}}; {\citet{2007AnA...462L..61C}}; {\citet{2007AnA...468..163D}}; {\citet{2007AJ....133..439C}}; {\citet{2007AJ....133.2258S}}; {\citet{2007AJ....133.2825R}}; {\citet{2007AJ....134.1162L}}; {\citet{2007ApJ...657..494B}}; {\citet{2007ApJ...659L..49A}}; {\citet{2007ApJS..173..104L}}; {\citet{2007MNRAS.374..445K}}; {\citet{2007MNRAS.379.1599L}}; {\citet{2007MNRAS.381.1400W}}; {\citet{2008AnA...481..661B}}; {\citet{2008AnA...482..961D}}; {\citet{2008AnA...484..469D}}; {\citet{2008AJ....135..580R}}; {\citet{2008AJ....135..785W}}; {\citet{2008AJ....135.1000M}}; {\citet{2008AJ....136.1290R}}; {\citet{2008ApJ...674..451B}}; {\citet{2008ApJ...676.1281M}}; {\citet{2008ApJ...681..579B}}; {\citet{2008ApJ...688..377S}}; {\citet{2008ApJ...689.1295K}}; {\citet{2008MNRAS.383..831P}}; {\citet{2008MNRAS.383.1385L}}; {\citet{2008MNRAS.385L..53C}}; {\citet{2008MNRAS.388..838D}}; {\citet{2008MNRAS.390..304P}}; {\citet{2008MNRAS.391..320B}}; {\citet{2009AnA...494..949S}}; {\citet{2009AnA...497..619Z}}; {\citet{2009AJ....137....1F}}; {\citet{2009AJ....137.3345C}}; {\citet{2009ApJ...703.1511K}}; {\citet{2009ApJ...706..328D}}; {\citet{2010AnA...515A..92S}}; {\citet{2010AnA...517A..53M}}; {\citet{2010AJ....139.1808S}}; {\citet{2010ApJ...710.1142B}}; {\citet{2010ApJ...715L.165R}}; {\citet{2010ApJ...718L..38A}}; {\citet{2010ApJS..190..100K}}; {\citet{2010MNRAS.404.1817Z}}; {\citet{2010MNRAS.406.1885B}}; {\citet{2010MNRAS.408L..56L}}; {\citet{2010MNRAS.409..552G}}; {\citet{2011AJ....141...97W}}; {\citet{2011AJ....141..203A}}; {\citet{2011AJ....142...64M}}; {\citet{2011AN....332..668P}}; {\citet{2011ApJ...732...56G}}; {\citet{2011ApJ...743...50C}}; {\citet{2011ApJS..197...19K}}; {\citet{2012AnA...542A.105L}}; {\citet{2012ApJ...748...74L}}; {\citet{2012ApJ...752...56F}}; {\citet{2012ApJ...753..156K}}; {\citet{2012ApJ...754...30P}}; {\citet{2012ApJ...755...94D}}; {\citet{2012ApJS..201...19D}}; {\citet{2012MNRAS.427.2457G}}; {\citet{2012MNRAS.427.3280F}}; {\citet{2012yCat.2314....0L}}; {\citet{2013AnA...557A..43B}}; {\citet{2013AJ....145....2F}}; {\citet{2013AJ....146..161M}}; {\citet{2013ApJ...772...79A}}; {\citet{2013ApJ...773...63A}}; {\citet{2013ApJ...777L..20L}}; {\citet{2013ApJS..205....6M}}; {\citet{2013MNRAS.430.1171D}}; {\citet{2013MNRAS.431.3222L}}; {\citet{2013MNRAS.433..457B}}; {\citet{2013MNRAS.433.2054S}}; {\citet{2013MNRAS.435.2474L}}; {\citet{2013Msngr.154...35M}}; {\citet{2013PASP..125..809T}}; {\citet{2014AnA...567A..43S}}; {\citet{2014AJ....147...20N}}; {\citet{2014AJ....147...34S}}; {\citet{2014AJ....148....6G}}; {\citet{2014AJ....148..129A}}; {\citet{2014ApJ...781....4L}}; {\citet{2014ApJ...783..122K}}; {\citet{2014ApJ...787..126L}}; {\citet{2014ApJ...792..119D}}; {\citet{2014ApJ...792L..17G}}; {\citet{2014ApJ...794..143B}}; {\citet{2014MNRAS.439..372M}}; {\citet{2014MNRAS.442.1586D}}; {\citet{2014MNRAS.445.3908L}}; {\citet{2014yCat.2328....0C}}; {\citet{2015AnA...574A.118P}}; {\citet{2015AJ....150..182K}}; {\citet{2015ApJ...802...61L}}; {\citet{2015ApJ...804...92S}}; {\citet{2015ApJ...812....3W}}; {\citet{2015ApJ...814..118B}}; {\citet{2015ApJS..219...33G}}; {\citet{2015MNRAS.449.3651M}}; {\citet{2015MNRAS.450.2486C}}; {\citet{2016AnA...589A..49S}}; {\citet{2016AJ....152...24W}}; {\citet{2016ApJ...817..112S}}; {\citet{2016ApJ...820...32B}}; {\citet{2016ApJ...821..120A}}; {\citet{2016ApJ...826...73P}}; {\citet{2016ApJ...830..144R}}; {\citet{2016ApJ...833...96L}}; {\citet{2016ApJS..224...36K}}; {\citet{2016ApJS..225...10F}}; {\citet{2016Natur.533..221G}}; {\citet{2016PhDT.......189A}}; {\citet{2016arXiv161205560C}}; {\citet{2016yCat.2343....0E}}; {\citet{2017AJ....153..196S}}; {\citet{2017AJ....154..112K}}; {\citet{2017AJ....154..147D}}; {\citet{2017ApJ...837...95B}}; {\citet{2017ApJS..231...15D}}; {\citet{2017MNRAS.464.3040Z}}; {\citet{2017MNRAS.465.4723K}}; {\citet{2018AnA...619L...8R}}; {\citet{2018AnA...620A.130P}}; {\citet{2018AJ....156...57D}}; {\citet{2018ApJ...867..109M}}; {\citet{2018ApJS..236...28T}}; {\citet{2018MNRAS.481.3548S}}; {\citet{2018RNAAS...2...33S}}; {\citet{2018RNAAS...2...50C}}; {\citet{2018RNAAS...2..205M}}; {\citet{2019AJ....157..231K}}; {\citet{2019AJ....158..182G}}; {\citet{2019ApJ...883..205B}}; {\citet{2019ApJS..240...19K}}; {\citet{2019MNRAS.486.1260Z}}; {\citet{2019MNRAS.489.1423Z}}; {\citet{2019RNAAS...3...30L}}; {\citet{2020AJ....159..257B}}; {\citet{2020ApJ...889...74M}}; {\citet{2020ApJ...898...77S}}; {\citet{2020ApJ...899..123M}}; {\citet{2021AJ....161...42B}}; {\citet{2021ApJS..253....7K}}; {\citet{2021ApJS..253....8M}}; {\citet{2021yCat.2367....0M}}; {\citet{2022AJ....163...47B}}; {\citet{2022AJ....163..242S}}; {\citet{2022ApJ...924...68V}}; {\citet{2022ApJ...926L..12S}}; {\citet{2022ApJ...935...15Z}}; {\citet{2023AnA...674A...1G}}; {\citet{2023AJ....166..103S}}; {\citet{2023ApJ...943L..16S}}; {\citet{2023ApJ...959...63S}}; {\citet{2024ApJ...967..115B}}}
\enddata
\tablecomments{References for ultracool dwarf discoveries, spectral types (optical/IR), parallaxes, Pan-STARRS 1 $rizy$ photometry, MKO $JHK$ photometry, WISE \emph{W1} used in the table and figures associated with this work are included above.}
\end{deluxetable*}

The observations included in EDP2 are very heterogeneous compared to those expected in the fully operational LSST survey. We created our initial match list by picking the closest matched Object within 5 arcseconds of the UCD position at epoch 2025-07-03, although nearly all adopted matches are within 1 arcsecond and none are beyond 2.1 arcseconds. In the future DR1, this would yield $rizy$ photometry for an UCD detected in deeps coadds in any band. In many cases, however, we find that the objects are missing some bands because there is no deep coadd. In these cases, we use the Source table to recover measurements from single visits. This works only if the UCD is bright enough to have been independently detected in that filter. If it is not, it should still appear in the ForcedSource table. In a few cases, we find that although a coadd existed, the UCD itself was in a poorly measured part of the coadd, and we adopt the Source photometry if possible. We initially queried the database without making use of the pipeline flags, but we conclude that sources with the \texttt{pixelFlags\_saturated} or \texttt{pixelFlags\_interpolated} flags should be excluded. We do not make use of the pipeline star-galaxy classifications in this paper because some genuine UCDs were misclassified; however, the science verification data had poorer image quality than is expected in the primary LSST survey. 

The proprietary photometry for each UCD is available to all Rubin Science Platform users at \url{/home/jgizis/PUBLIC/LSST\_EDP2\_UCD\_all.tbl} and may be read with the following Python code on the Rubin Science Platform:

\begin{verbatim}
from astropy.table import Table
d1='/home/jgizis/PUBLIC/'
fname='LSST_EDP2_UCD_all.tbl'
lsst=Table.read(d1+fname,format='ascii.ipac')
\end{verbatim}

Overall, we adopted the Object photometry if it was based on 3 or more images (type 1 in the file), otherwise the median of the Source measurements (type 2), and finally the median of the ForcedSource measurements (type 3). In cases where there were no images in that filter at all, or all measurements were saturated or otherwise problematic according to the pipeline flags, there is no data listed. Some objects with $r>24$ or $i>23$ had estimated errors greater than 0.3 magnitudes; their photometry was rejected but listed as source type 4. After excluding members of star-forming regions that are unrepresentative of the field population, a total of 336 UCDs appear in the coadds. 
We also match to the Sources in the large area of sky that have only single visits, yielding another 618 matches. These have no ObjectId. The original discovery papers, spectroscopic classifications, and infrared photometry are cited in Table~\ref{tab:ref}.   

All tables, figures and analysis are in the observed EDP2 system. The EDP2 documentation notes that there are small calibration offsets from the AB system ($m_{\rm AB} = m_{\rm obs} - m_{\rm offset}$) that will be removed in DR1. The offsets $r_{\rm offset} =+0.001$, $z_{\rm offset}-0.001$, $y_{\rm offset}-0.002$ are negligible, but the offset is more significant for $i_{\rm offset} = -0.011$. These offsets should be applied if users wish to compare to model predictions or future data releases.  

We investigate the possibility that there might be significant differences between the two LSST Camera detector types, E2V and ITL, for our extremely red sources. (The calibration procedure should remove such differences for typical stars.) We identify UCDs which have six or more Source measurements in each detector type for AB mag $<21$, take the median magnitude for each detector type, and calculate the mean difference $m_{\rm ITL} - m_{\rm E2V}$ between the detector types. The seven in $i$ have mean $-0.025$ and standard deviation 0.013; the seven in $z$ have mean $+0.004$ and a standard deviation of 0.006; the six in $y$ have mean $-0.002$ and a standard deviation of 0.012. (None of the UCDs meet the criteria in $r$ band.) 
Offsets between deep coadd photometry and individual detectors should typically be approximately half as much. 
The ITL detectors are preferentially on the outer parts of the field of view, so it is also possible that the $i$ band effects are due to radial dependence of the filter response. 
We conclude that for $y$ and $z$ bands any detector or radial effect is negligible for this work. We choose not to apply any $i$ band corrections in this work, but caution that searches for $i$-band variability at the few percent level may need to consider the detector types or radial position.

To put the main ultracool dwarf sample in context, we also matched two other datasets to EDP2 Object data only. We selected stars within one arcsecond of the predicted position of the Gaia Catalog of Nearby Stars (GCNS; \citealt{2021AnA...649A...6G}) for $15.5<G<20.0$, ra$>300$, and $-30 < Dec < +5$ to obtain a representative sample of 2138 low-luminosity stars, mostly M dwarfs. We also matched the DES Y6 ultracool dwarf catalog \citep{2023MNRAS.522.1951D} using a one arcsecond radius; this will miss nearby, high-proper motion objects, but we are most interested in a pure sample. After rejecting a small number of bad matches, this yielded 1701 matches in $i$-band, 1650 matches in $z$-band, and 1409 matches in $y$-band. The different sample sizes are due to the differences in deep coadd coverage. 

\section{Discussion\label{sec:discussion}}

\subsection{Ultracool Dwarfs in the LSST photometric system\label{sec:colors}}

\begin{figure*}[htb]
    \centering
    \includegraphics[width=0.9\textwidth]
    {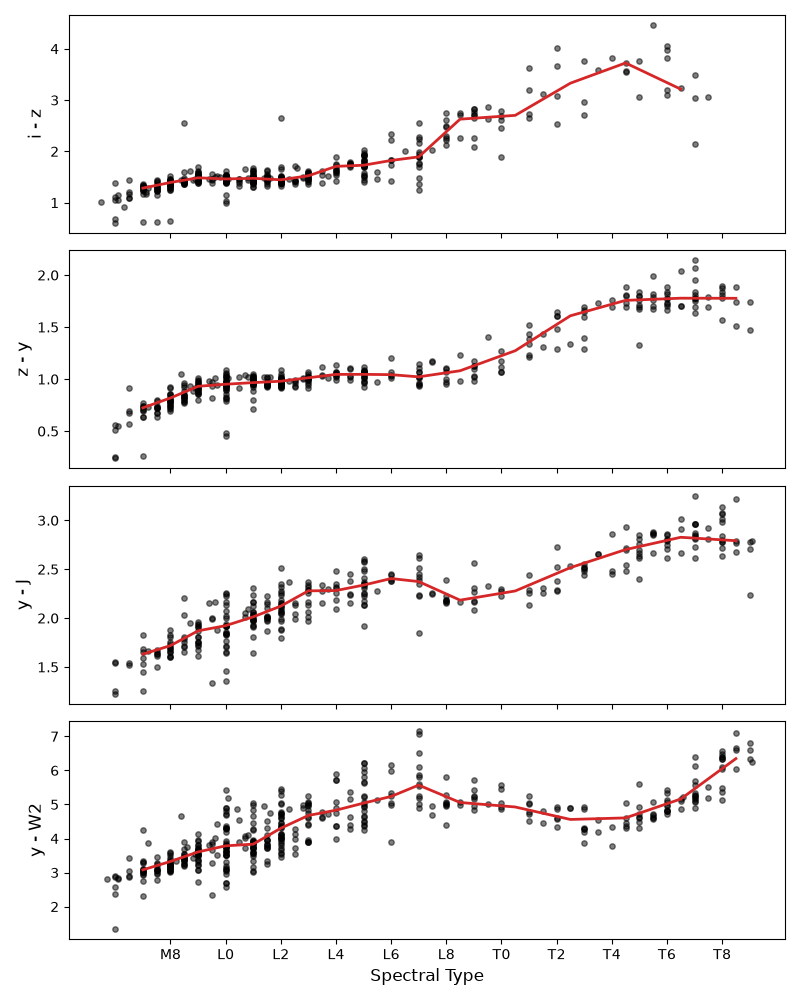}
    \caption{Color as a function of spectral type as compiled in the Ultracool Sheet. See Table~\ref{tab:ref} for references. The median colors (Table~\ref{tab:medians}) are also shown as red curves. }
    \label{fig:spt_colors}
\end{figure*}

The EDP2 ultracool dwarf sample allows us to characterize the on-sky LSST photometric system as a function of spectral type from M7 to T8. 
We make use of the literature $JH_{\rm MKO}$ \citep{Simons:2002kx} and $W1$ WISE \citep{2010AJ....140.1868W} photometry compiled in the Ultracool Sheet; the citations for these measurements are included in  Table~\ref{tab:ref}. Figure~\ref{fig:spt_colors} plots colors as a function of spectral type. Median colors for each spectral type, binning by one type for M and L dwarfs and two types for T dwarfs, are given in Table~\ref{tab:medians}.  

\begin{figure*}[htb]
    \centering
    \includegraphics[width=\textwidth]
    {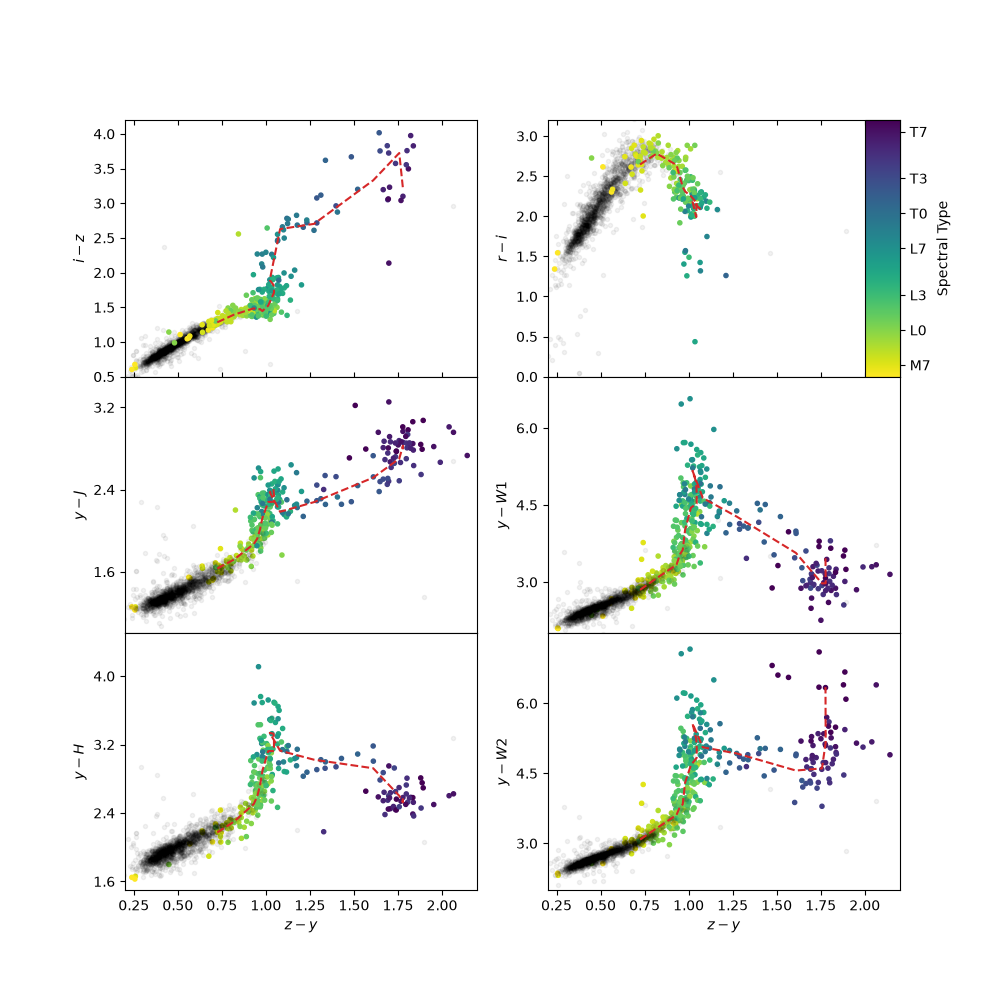}
    \caption{LSST EDP2 colors for ultracool dwarfs, color coded by spectral type. Black dots are a selection of stars, mostly M dwarfs, from the Gaia Catalog of Nearby Stars. The median colors (Table~\ref{tab:medians} are shown as red dashed lines.}
\label{fig:colors}
\end{figure*}

 We also plot colors as a function of $z-y$ color in Figure~\ref{fig:colors}. The trends are consistent with those seen in previous studies \citep{2015AnA...574A..78S,2018ApJS..234....1B}. L dwarfs gradually become redder in $i-z$ and $z-y$ with later types, but trend bluer in $r-i$ as $i$-band becomes dominated by the broad K feature \citep{1998AnA...338.1066T}. The L/T transition is marked by abrupt changes in color.  Around L6, the median color is $z-y \approx 1.05$ and $y-J \approx 2.4$, but this turns bluer in $y-J$ and $y-W1$ in the transition. It is evident in Figure~\ref{fig:colors} that some L dwarfs lie above (redder than) this turnaround, with $y-J >2.4$ and $y-W1>5.2$. These outliers are the late-type peculiar red ($J-K>2.0$) L dwarfs, often with low surface gravity \citep{2013ApJ...772...79A}. The T dwarfs trend redder in $z-y$ and $y-J$, but bluer in $y-W1$, with spectral type down to T8; the very coolest (T8-T9 for $z0y$; T5-T8 for $i-z$) objects should be viewed with caution as they have large uncertainties and detection biases.

 An important future goal for Rubin Observatory is the identification and classsification of new ultracool dwarfs.  The present dataset may be used as input to a training set for machine learning methods, discussed extensively by \citet{2019MNRAS.488.2263B} and \citet{2025AJ....170..360Z}. It can be supplemented with PS1 ultracool dwarf photometry using the transformations in Section~\ref{sec:transforms}. Another demonstrated method is the template-fitting photo-type method developed by \citet{2015AnA...574A..78S}. They used polynomial fits to determine typical colors as a function of spectral type, including $iz_{\rm SDSS}$ and $YJ_{\rm MKO}$. We fit the same order polynomial functions to our $izy$ dataset and report the results in Table~\ref{tab:poly}. These are a 5th order polynomial for $i-z$ and a 4th order polynomial for $z-y$. As they discuss for the $Y-J_{\rm MKO}$, the $y-J$ color is not monotonic across the L/T transition, and we follow them in fitting a 2nd order polynomial for $y-J$ for M7-L7 and a 1st order polynomial for L8-T8, with a discontinuity between L7 and L8. In our fits, the L8 template fit is $-0.271$ magnitudes bluer in $z-J$ than the L7 template. 

\begin{figure}[htb]
    \centering
    \includegraphics[width=\columnwidth]
    {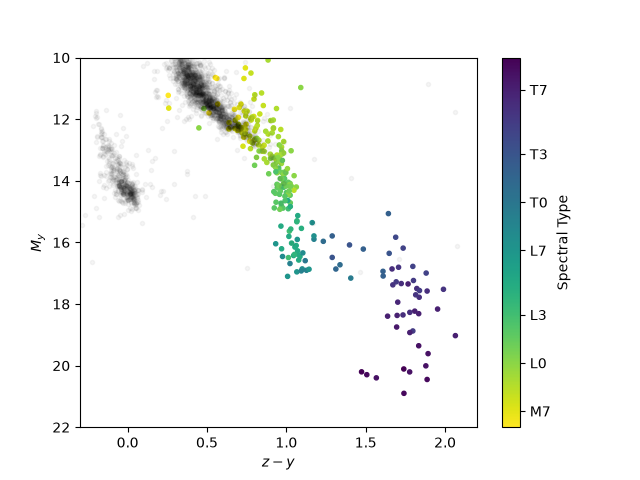}
    \caption{Absolute magnitudes as a function of color.  The GCNS main sequence and white dwarf sequence are shown as black dots. Symbols as in Figure~\ref{fig:colors}.} 
\label{fig:hr}
\end{figure}

 Many of the ultracool dwarfs have measured parallaxes compiled in the Ultracool Sheet. We list the median absolute magnitudes in Table~\ref{tab:absmag} and show the $z-y$, $M_y$ H-R diagram in Figure~\ref{fig:hr}. By chance, our sample does not include $y$-band detections of any L6 dwarfs that have parallaxes. The figure demonstrates the great challenges in estimating absolute magnitudes and distances from LSST colors alone: the mid-L and mid-T dwarf sequences are extremely steep with significant scatter, and the L/T transition is not monotonic. Indeed, in our sample, the median L8 dwarf is ${\sim}0.5$ magnitudes intrinsically dimmer than the median T2 dwarf at $y$ band.  

\begin{deluxetable*}{ccccccccccccccccc}
\centerwidetable
\tabletypesize{\scriptsize}
\tablecaption{Median Colors \label{tab:medians}}
\tablehead{
\colhead{SpT} & 
\colhead{$r-i$} & \colhead{$N_{r-i}$} &
\colhead{$i-z$} & \colhead{$N_{i-z}$} &
\colhead{$z-y$} & \colhead{$N_{z-y}$} &
\colhead{$y-J$} & \colhead{$N_{y-J}$} &
\colhead{$y-H$} & \colhead{$N_{y-H}$} &
\colhead{$z-J$} & \colhead{$N_{z-J}$} &
\colhead{$y-W1$} & \colhead{$N_{y-W1}$} &
\colhead{$y-W2$} & \colhead{$N_{y-W2}$} 
}
\startdata
M7.0-8.0 & 2.65 & 30 & 1.28 & 32 & 0.72 & 21 & 1.63 & 14 & 2.17 & 12 & 2.30 & 23 & 2.85 & 28 & 3.08 & 28 \\
M8.0-9.0 & 2.78 & 28 & 1.39 & 45 & 0.82 & 39 & 1.72 & 23 & 2.30 & 22 & 2.53 & 32 & 3.08 & 46 & 3.33 & 46 \\
M9.0-10.0 & 2.64 & 24 & 1.48 & 33 & 0.93 & 25 & 1.87 & 21 & 2.51 & 21 & 2.79 & 29 & 3.33 & 34 & 3.61 & 34 \\
L1.0-L1.0 & 2.49 & 37 & 1.46 & 56 & 0.95 & 36 & 1.92 & 29 & 2.60 & 29 & 2.84 & 61 & 3.54 & 48 & 3.79 & 48 \\
L1.0-L2.0 & 2.36 & 38 & 1.47 & 60 & 0.97 & 40 & 2.01 & 33 & 2.72 & 32 & 2.98 & 64 & 3.62 & 46 & 3.83 & 46 \\
L2.0-L3.0 & 2.31 & 16 & 1.45 & 42 & 0.98 & 37 & 2.12 & 27 & 2.89 & 20 & 3.09 & 40 & 4.02 & 42 & 4.30 & 42 \\
L3.0-L4.0 & 2.25 & 14 & 1.52 & 20 & 1.01 & 19 & 2.28 & 15 & 3.12 & 14 & 3.26 & 22 & 4.45 & 20 & 4.68 & 20 \\
L4.0-L5.0 & 2.17 & 12 & 1.71 & 18 & 1.05 & 14 & 2.28 & 12 & 3.13 & 10 & 3.33 & 21 & 4.53 & 14 & 4.83 & 14 \\
L5.0-L6.0 & 2.17 & 13 & 1.73 & 27 & 1.05 & 19 & 2.34 & 20 & 3.29 & 14 & 3.36 & 29 & 4.70 & 22 & 5.04 & 22 \\
L6.0-L7.0 & 1.99 & 3 & 1.82 & 7 & 1.04 & 5 & 2.41 & 5 & 3.33 & 3 & 3.43 & 8 & 4.94 & 7 & 5.24 & 7 \\
L7.0-L8.0 & 2.18 & 6 & 1.89 & 16 & 1.02 & 13 & 2.37 & 12 & 3.34 & 8 & 3.44 & 19 & 5.17 & 14 & 5.57 & 14 \\
L8.0-T0.0 & 2.06 & 7 & 2.63 & 21 & 1.08 & 16 & 2.18 & 15 & 3.13 & 8 & 3.28 & 23 & 4.64 & 18 & 5.06 & 18 \\
T0.0-T2.0 & \nodata & 2 & 2.70 & 10 & 1.27 & 13 & 2.28 & 9 & 3.02 & 9 & 3.54 & 14 & 4.27 & 13 & 4.93 & 13 \\
T2.0-T4.0 & \nodata & 0 & 3.33 & 8 & 1.61 & 13 & 2.52 & 14 & 2.92 & 9 & 4.06 & 24 & 3.57 & 16 & 4.56 & 16 \\
T4.0-T6.0 & \nodata & 2 & 3.72 & 7 & 1.76 & 21 & 2.70 & 21 & 2.60 & 17 & 4.50 & 36 & 2.97 & 20 & 4.61 & 20 \\
T6.0-T8.0 & \nodata & 0 & 3.21 & 10 & 1.78 & 25 & 2.83 & 24 & 2.52 & 21 & 4.67 & 34 & 2.98 & 30 & 5.16 & 30 \\
L8.0-Y0.0 & \nodata & 0 & \nodata & 0 & 1.78 & 11 & 2.79 & 19 & 2.57 & 12 & 4.66 & 15 & 3.51 & 19 & 6.35 & 19 \\
\enddata
\end{deluxetable*}

\begin{deluxetable*}{lllllll}
\centerwidetable
\tabletypesize{\scriptsize}
\tablecaption{Color Polynomials \label{tab:poly}}
\tablehead{
\colhead{Color} & \colhead{$a_0$} & 
\colhead{$a_1$} & \colhead{$a_2$} &\colhead{$a_3$} & 
\colhead{$a_4$} & \colhead{$a_5$} 
}
\startdata
$i-z$ & -10.207 & 4.15963 &
-0.563747 & 0.035897638 &
-0.00106364617 & 1.194818e-05 \\
$z-y$ & -2.499 & 0.88744 &
-0.082645 & 0.003282148 &
-4.5094e-05 &  0 \\
$y-J$ ($\le$L7) & 0.517 &
0.182757 & -0.0041167 &
0 & 0\\
$y-J$ ($\ge$L8) & 0.769 &
0.077407 & 0 &
0 & 0\\
\enddata
\tablecomments{Dependence of color $c$ on spectral type $t$ defined by
  polynomials $c = \sum_{i=0}^N a_i t^i$ , where the correspondance
  betwen $t$ and spectral type is 7-9 represents M7-M9, 10-19
  represents L0-L9, and 20-29 represents T0-T9.}
\end{deluxetable*}

\begin{deluxetable}{ccccccc}
\centerwidetable
\tabletypesize{\scriptsize}
\tablecaption{Median Absolute Magnitudes\label{tab:absmag}}
\tablehead{
\colhead{SpT} & \colhead{$M_i$} & \colhead{$N_{i}$} &
\colhead{$M_z$} & \colhead{$N_{z}$} &
\colhead{$M_y$} & \colhead{$N_{y}$} 
}
\startdata
M7.0-M8.0 & 13.94 & 57 & 12.84 & 35 & 12.11 & 27 \\
M8.0-<9.0 & 14.78 & 76 & 13.28 & 50 & 12.38 & 47 \\
M9.0-L0.0 & 15.33 & 42 & 13.87 & 37 & 12.81 & 28 \\
L0.0-L1.0 & 15.86 & 53 & 14.37 & 50 & 13.44 & 36 \\
L1.0-L2.0 & 16.51 & 38 & 14.99 & 41 & 14.07 & 27 \\
L2.0-L3.0 & 16.87 & 28 & 15.39 & 24 & 14.44 & 19 \\
L3.0-L4.0 & 17.49 & 11 & 16.17 & 9 & 15.47 & 4 \\
L4.0-L5.0 & 18.34 & 11 & 16.38 & 12 & 15.54 & 7 \\
L5.0-L6.0 & 18.76 & 17 & 16.99 & 18 & 16.18 & 12 \\
L6.0-L7.0 & 17.67 & 2 & 17.02 & 1 & \nodata & 0 \\
L7.0-L8.0 & 19.88 & 13 & 17.86 & 12 & 16.46 & 8 \\
L8.0-T0.0 & 20.33 & 15 & 17.73 & 13 & 16.86 & 9 \\
T0.0-T2.0 & 20.49 & 5 & 17.71 & 5 & 16.66 & 4 \\
T2.0-T4.0 & 20.72 & 9 & 18.00 & 11 & 16.36 & 9 \\
T4.0-T6.0 & 22.13 & 9 & 19.04 & 23 & 17.26 & 12 \\
T6.0-T8.0 & 23.15 & 11 & 20.04 & 27 & 18.20 & 18 \\
T8.0-Y0.0 & \nodata & 0 & 21.87 & 12 & 20.20 & 13 \\
\enddata
\end{deluxetable}


\subsection{Comparison to Pan-STARRS and Dark Energy Survey\label{sec:transforms}}

\begin{figure*}[htb]
    \centering
    \includegraphics[width=\textwidth]
    {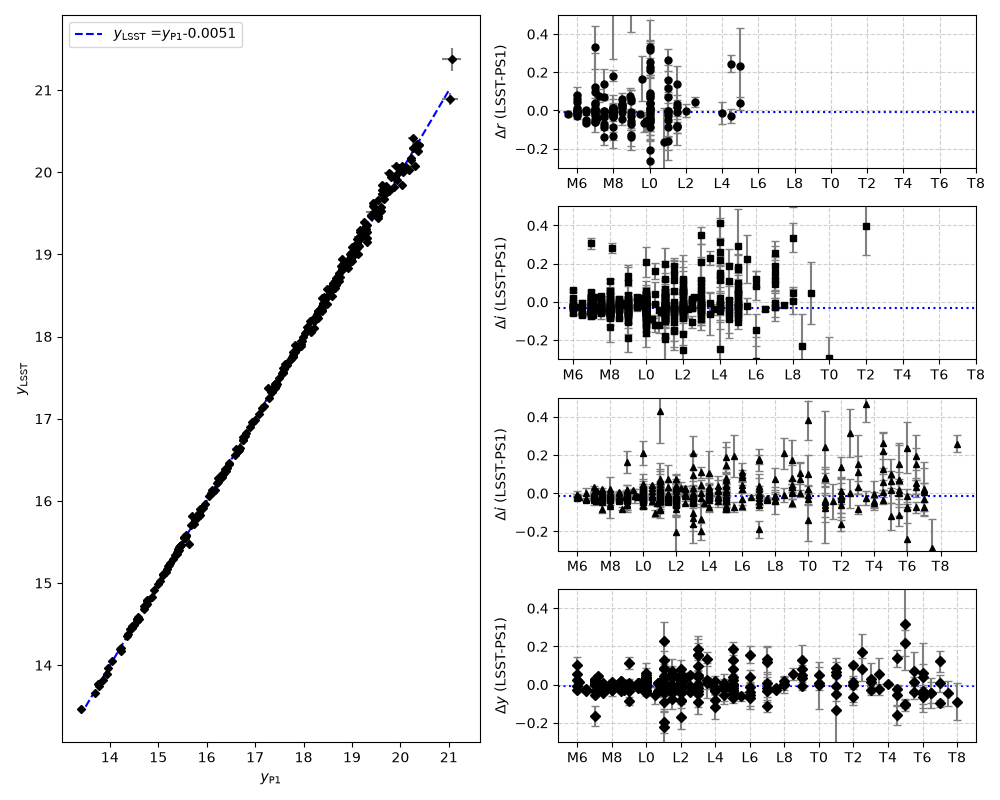}
    \caption{Comparison of LSST EDP2 photometry to PS2. The data is consistent with a constant offset in each band. }
    \label{fig:lsst_P1_rizy}
\end{figure*}

Polynomial color transformations between LSST EDP2 and other surveys are given in Rubin RTN-125 \citep{2026rubn.rept....6T}, but ultracool dwarfs are outside their range of validity.\citet{2025AJ....170..360Z} computed color terms based on theoretical synthetic spectra (their Figure 1). 657 of the EDP2 ultracool dwarfs have PS1 photometry and the differences in each band are plotted in Figure~\ref{fig:lsst_P1_rizy}. Table~\ref{tab:offsets} reports the results of fitting a constant offset between the full sample of EDP2 LSST with PS1 photometry using emcee \citep{2013PASP..125..306F} with uniform priors. The $r$, $i$, $z$ filters are very similar, and as expected, the differences between the two systems even for ultracool dwarfs are less than 0.03 magnitudes. However, the results for $y$ are unexpected: The measured difference is $-0.005\pm 0.001$ mags for early L dwarfs and $-0.001\pm0.005$ for T dwarfs, but was expected to be ${\sim}0.1$ for L dwarfs and ${\sim}0.2$ for T dwarfs. One possibility is that the red tail of the $y$ band response, which is set by the detectors, is not as sensitive as expected. 

\begin{deluxetable}{lllll}
\centerwidetable
\tabletypesize{\scriptsize}
\tablecaption{LSST-PS1 Photometric Offsets \label{tab:offsets}}
\tablehead{
\colhead{Band} & \colhead{All UCDs} & 
\colhead{L0-L4.5} &  \colhead{L5-L9} & 
\colhead{T Dwarfs} 
}
\startdata
$r$ (EDP2-PS1)   & $-0.010\pm0.001$ & $+0.010 \pm 0.005$ & $+0.111 \pm 0.033$ &\nodata \\
$i$  (EDP2-PS1)  & $-0.032\pm0.001$ &  $-0.033 \pm 0.001$ & $0.003  \pm 0.004$ &  \nodata  \\
$z$ (EDP2-PS1)  & $-0.014 \pm 0.001$  & $-0.014 \pm 0.001$ &  $-0.011 \pm 0.002$  &  $-0.012 \pm 0.004$  \\
$y$ (EDP2-PS1)  & $-0.005\pm0.001$  & $-0.005\pm0.001$  &  $-0.008\pm0.002$ & $-0.001 \pm 0.005$ \\
\enddata
\end{deluxetable}

We investigate by using the flux-calibrated, telluric-corrected 0.6-2.4 micron spectra of the T5 dwarf 2MASS J05591914$-$1404488  \citep{2003ApJ...594..510B,2006ApJ...637.1067B},
the T7 dwarf WISEPC J234026.62$-$074507.2 \citep{Kirkpatrick:2011qy}, and the 
T8 dwarf 2MASSI J0415195$-$093506 \citep{2008ApJ...689.1295K,2004AJ....127.2856B} distributed by the Roman Science Center.\footnote{These spectra are available at \url{https://roman.ipac.caltech.edu/page/brown-dwarf-spectra-html}}. We calculate predicted PS1 and EDP2 magnitudes using the {\texttt{speclite}} package and report the Predicted minus Observed magnitudes in Table~\ref{tab:spectra}. The $zy_{P1}$ and $z$ magnitudes are in reasonably good agreement, but the calibration of the spectrum of WISEPC J234026.62$-$074507.2 is evidently too bright by ${\sim}0.09$ mags. The comparison confirms that the EDP2 $y$ system is ${\sim}0.2$ magnitudes fainter than expected for T dwarfs. Detailed study of the Rubin on-sky performance is needed to understand if the $y$ filter and detector has a different response than expected from laboratory measurements.

\begin{deluxetable}{lrrrr}
\centerwidetable
\tabletypesize{\scriptsize}
\tablecaption{Spectral Synthesis Comparison 
\label{tab:spectra}}
\tablehead{
\colhead{Object} & 
\colhead{$\Delta z_{\rm P1}$} & 
\colhead{$\Delta y_{\rm P1}$} & 
\colhead{$\Delta z_{\rm EDP2}$} & 
\colhead{$\Delta y_{\rm EDP2}$} 
}
\startdata
2MASS J05591914$-$1404488 & 
-0.02 & +0.05 & -0.03 & -0.13 \\
2MASSI J0415195$-$093506 & 
\nodata & -0.01 & -0.05 & -0.23 \\
WISEPC J234026.62$-$074507.2 & 
-0.07 & -0.09 & -0.09 & -0.35 \\
\enddata
\end{deluxetable}

\begin{figure}[htb]
    \centering
    \includegraphics[width=\columnwidth]
    {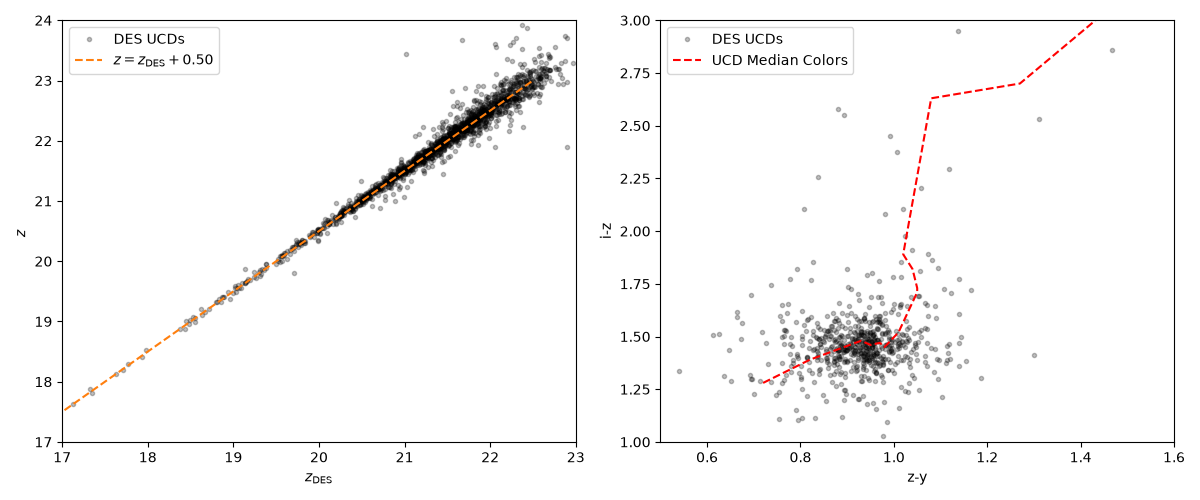}
    \caption{LSST detections of the DES Y6 UCD sample \protect\citep{2023MNRAS.522.1951D}. Over 99\% of these sources are L dwarfs in the DES classification, and the LSST colors are consistent.}
\label{fig:des}
\end{figure}

Our comparison to the DES ultracool dwarf sample is a demonstration that LSST EDP2 can be used to detect distant L dwarfs; future LSST releases should cover the full DES footprint and reach greater depth. The DES filters are all shifted to the red compared to LSST, and large color effects are expected. Figure~\ref{fig:des} shows that LSST deep coadds detect the DES ultracool dwarfs, as expected, and we find $i=i_{\rm DES} + 0.45$, $z=z_{\rm DES} + 0.50$, and $y=Y_{\rm DES} + 0.09$. This is an early L sample; 63\% are L0; 33\% are L1-L4; and $<1\%$ are T dwarfs according to the \citet{2023MNRAS.522.1951D} photometric classifications. LSST EDP2 clearly detects the DES objects down to $z \approx 23$, which according to Table~\ref{tab:absmag} is a distance of ${\sim}400$pc for L1.  A nominal ten-year coadd depth of $z \approx 25.6$ would reach ${\sim}1.3$ kpc.

\section{Conclusions\label{sec:conclusions}}

Our analysis of known ultracool dwarfs provides the first empirical description of the field population in the on-sky LSST system over the spectral type M7 to T8. We have emphasized the observational properties of the sample. Future work by the Stars, Milky Way \& Local Volume Science Collaboration Solar Neighborhood Working Group 
(Z. Shakespear et al., in prep.) will compare the empirical colors to theoretical expectations from model atmospheres.  The present sample provides a solid foundation for future searches for ultracool dwarfs. It also points to the need for a better understanding of the on-sky system response for the LSST Camera system for extremely red spectral energy distributions. As LSST continues, an improved understanding of the photometric calibration, larger UCD sample size, greater sky coverage, and repeated observations will allow investigations of the relationship between photometric colors and effective temperature, metallicity, surface gravity, the L/T transition, and even magnetic activity \citep{2012ApJ...756...47S}.  

\begin{acknowledgments}

This paper was created in the nursery of the Vera C. Rubin Legacy Survey of Space Time Science Collaborations and particularly of the
Stars, Milky Way, and Local Volume Science Collaboration (SMWLV SC). The authors acknowledge the support of the Vera C. Rubin Legacy Survey
of Space and Time SMWLV SC that provided opportunities for collaboration and exchange of ideas and knowledge. We thank Eli Rykoff, Eduardo Mart{\'\i}n, and Robert Lupton for helpful comments on the manuscript.  
This work has benefited from The UltracoolSheet at \url{http://bit.ly/UltracoolSheet}, maintained by Will Best, Trent Dupuy, Michael Liu, Aniket Sanghi, Rob Siverd, and Zhoujian Zhang, and developed from compilations by \citet{2012ApJS..201...19D, 2013Sci...341.1492D, 2014ApJ...792..119D, 2016ApJ...833...96L, 2018ApJS..234....1B, 2021AJ....161...42B, 2023ApJ...959...63S, 2023AJ....166..103S}.

This research uses services or data provided by the Rubin Science Platform at NSF-DOE Vera C. Rubin Observatory, which is jointly funded by the U.S. National Science Foundation and the U.S. Department of Energy, Office of Science. This material is based upon work supported in part by the National Science Foundation through Cooperative Agreements AST-1258333 and AST-2241526 and Cooperative Support Agreements AST-1202910 and 2211468 managed by the Association of Universities for Research in Astronomy (AURA), and the Department of Energy under Contract No. DE-AC02-76SF00515 with the SLAC National Accelerator Laboratory managed by Stanford University. Additional Rubin Observatory funding comes from private donations, grants to universities, and in-kind support from LSST-DA Institutional Members.

This publication is based in part on proprietary Rubin Observatory Legacy Survey of Space and Time (LSST) data, and was prepared in accordance with the Rubin Observatory data rights and access policies. All authors of this publication meet the
requirements for co-authorship of proprietary LSST data.

\end{acknowledgments}

\facilities{Rubin:Simonyi, Rubin:USDAC}

\software{astropy \citep{2022ApJ...935..167A}, numpy \citep{2020Natur.585..357H}, matplotlib \citep{2007CSE.....9...90H}, emcee \citep{2013PASP..125..306F}, speclite \citep{kirkby_2024_13225530}}

\bibliography{astrobib2}{}
\bibliographystyle{aasjournalv7}

\end{document}